\documentclass[reprint,superscriptaddress,amsmath, amssymb,aps,prd,notitlepage,longbibliography,floatfix,nofootinbib,twocolumn]{revtex4-1}

\usepackage{booktabs}
\usepackage{subcaption}
\usepackage{amsmath}
\usepackage{lipsum}
\allowdisplaybreaks[4]
\usepackage{cancel}
\usepackage{extarrows}
\usepackage{tensor}     
\usepackage{float}
\usepackage[final]{graphicx}   
\usepackage[
colorlinks=true,        
citecolor=blue,         
linkcolor=blue,         
urlcolor=blue           
]{hyperref}             
\usepackage{bm}         
\usepackage{xcolor}     
\usepackage{lipsum}
\usepackage{color}      
\usepackage[utf8]{inputenc} 
\usepackage[section]{placeins} 
\usepackage{appendix}
\usepackage{units}
\usepackage[capitalise]{cleveref}
\usepackage{units}
\usepackage{makecell}
\usepackage{caption}
\newcommand{\nc}{\newcommand*}

\nc{\xbar}{\bar{x}}
\nc{\rhoeq}{\rho_{\mathrm{eq}}}
\nc{\zeq}{z_{\mathrm{eq}}}
\nc{\tla}{\tilde{\lambda}}
\nc{\bt}{\beta}
\nc{\dt}{\delta}
\nc{\Dt}{\Delta}
\nc{\vj}{\vec{j}}
\nc{\vl}{\vec{l}}
\nc{\hx}{\hat{x}}
\nc{\hy}{\hat{y}}
\nc{\bj}{\bm{j}}
\nc{\mJ}{\mathcal{J}}
\nc{\mP}{\mathcal{P}}
\nc{\Msun}{M_\odot}
\nc{\app}{\approx}
\nc{\av}[1]{\langle #1 \rangle}
\nc{\eq}[1]{Eq.~\eqref{#1}}
\nc{\al}{\alpha}
\nc{\Xstar}{X_{\ast}}
\nc{\fpbh}{f_{\mathrm{pbh}}}
\nc{\vth}{\vec{\theta}}
\nc{\vla}{\vec{\lambda}}
\nc{\vd}{\vec{d}}
\nc{\Mmin}{M_{\mathrm{min}}}
\nc{\rmd}{\mathrm{d}}
\nc{\mmin}{{m_{\mathrm{min}}}}
\nc{\mmax}{{m_{\mathrm{max}}}}
\nc{\mR}{\mathcal{R}}
\nc{\tmR}{\tilde{\mathcal{R}}}
\nc{\s}{\sigma}
\nc{\ogw}{\Omega_{\mathrm{GW}}}
\nc{\addref}{[\textcolor{red}{add ref}] }
\nc{\Om}{\Omega}
\nc{\gm}{\gamma}
\nc{\Gm}{\Gamma}
\nc{\gpcyr}{\mathrm{Gpc}^{-3}\,\mathrm{yr}^{-1}}
\nc{\Eq}[1]{Eq.~\eqref{#1}}
\nc{\Fig}[1]{Fig.~\ref{#1}}
\nc{\Table}[1]{Table~\ref{#1}}
\nc{\lvc}{LIGO/Virgo} 
\nc{\Sec}[1]{Sec.~\ref{#1}}
\nc{\eg}{\textit{e.g.~}}
\nc{\SNR}{\mathrm{SNR}}
\nc{\be}{\mathbf{\epsilon}}
\nc{\bn}{\mathbf{n}}
\nc{\bd}{\mathbf{d}}
\nc{\ba}{\mathbf{a}}
\nc{\eps}{\epsilon}
\nc{\bnu}{\mathbf{\nu}}
\nc{\mb}{\mathbf}
\nc{\bbt}{\mathbf{t}}
\nc{\bth}{\mathbf{\theta}}
\nc{\bep}{\mathbf{\epsilon}}
\nc{\uni}{\mathrm{U}}
\nc{\logu}{\operatorname{\mathrm{log-U}}}
\nc{\RN}{\mathrm{RN}}
\nc{\BN}{\mathrm{BN}}
\nc{\GN}{\mathrm{GN}}
\nc{\mcN}{\mathcal{N}}
\nc{\GWB}{\mathrm{GW}}
\nc{\yr}{\mathrm{yr}}
\nc{\Am}{\mathcal{A}}
\nc{\Dm}{\mathcal{D}}
\nc{\Hm}{\mathcal{H}}
\nc{\sovast}{Soviet Ast.}

\nc{\mrm}{\mathrm}
\nc{\BE}{B\scriptsize{AYES}\normalsize{E}\scriptsize{PHEM}\normalsize  }

\nc{\Ostgw}{\Omega_{\mathrm{GW}}^{\mathrm{ST}}}
\nc{\Ottgw}{\Omega_{\mathrm{GW}}^{\mathrm{TT}}}
\nc{\Ovlgw}{\Omega_{\mathrm{GW}}^{\mathrm{VL}}}
\nc{\Oslgw}{\Omega_{\mathrm{GW}}^{\mathrm{SL}}}
\nc{\cosxi}{\beta}

\nc{\gmPL}{\gamma_{\mathrm{PL}}}
\nc{\APL}{A_{\mathrm{PL}}}

\def\[{\left[}
\def\]{\right]}

\def\e{\begin{equation}}
\def\q{\end{equation}}
\def\m{\begin{eqnarray}}
\def\n{\end{eqnarray}}
\nc{\red}[1]{\textcolor{red}{#1}}

\begin{document}


\title{The Neutrino Mass Hierarchy Determined by Cosmological data in $\Lambda$CDM model in Tension with Neutrino Oscillation Experiments}

\author{Ye-Huang Pang}
\affiliation{School of Fundamental Physics and Mathematical Sciences, Hangzhou Institute for Advanced Study, UCAS, Hangzhou 310024, China}
\affiliation{School of Physical Sciences,
    University of Chinese Academy of Sciences,
    No. 19A Yuquan Road, Beijing 100049, China}
\author{Xue Zhang}
\email{corresponding author: zhangxue@yzu.edu.cn}
\affiliation{Center for Gravitation and Cosmology,
    College of Physical Science and Technology,
    Yangzhou University, Yangzhou 225009, China}
\author{Qing-Guo Huang}
\email{corresponding author: huangqg@itp.ac.cn}
\affiliation{School of Fundamental Physics and Mathematical Sciences, Hangzhou Institute for Advanced Study, UCAS, Hangzhou 310024, China}
\affiliation{School of Physical Sciences,
    University of Chinese Academy of Sciences,
    No. 19A Yuquan Road, Beijing 100049, China}
\affiliation{Institute of Theoretical Physics, Chinese Academy of Sciences, Beijing 100190, China}


\begin{abstract}
We test how well cosmological data accommodate the atmospheric neutrino mass-squared splitting inferred from oscillation experiments. We sample the mass eigenstates $m_1$ and $m_3$ independently with uniform priors, fix the solar splitting $\Delta m_{21}^2$ to its oscillation value, and infer the signed splitting $\Delta m_{31}^2=m_3^2-m_1^2$. We analyze the P-ACT-LB dataset within the $\nu_{1,3}\Lambda$CDM and $\nu_{1,3}w_0w_a$CDM models and include an additional $H_0$ prior in their early dark energy (EDE) extensions. In all cosmological models considered, the marginalized posterior of $\Delta m_{31}^2$ peaks near zero.
We therefore use the $Q_{\mathrm{DMAP}}$ statistic to assess the consistency between cosmological constraints on the atmospheric neutrino mass-squared splitting and neutrino oscillation measurements.
In the $\Lambda$CDM model, this metric indicates a tension of $1.97\,\sigma$ for normal hierarchy and $3.16\,\sigma$ for inverted hierarchy with P-ACT-LB data.
Allowing late-time dark energy to evolve in the $w_0w_a$CDM model reduces the tension to below $1\,\sigma$ for both orderings with the same data. The early dark energy extensions, analyzed with an additional $H_0$ prior, give intermediate tensions for each ordering.

\end{abstract}
\maketitle

\section{Introduction} 

The discovery of neutrino oscillations stands as conclusive evidence that neutrinos are massive, marking a landmark achievement in the field of particle physics. This phenomenon is characterized by the transformation of neutrino flavors ($\nu_e,\nu_\mu,\nu_\tau$) during their propagation, definitively establishing that at least two of the three neutrino mass eigenstates ($\nu_1,\nu_2,\nu_3$) have non-zero mass. The Pontecorvo-Maki-Nakagawa-Sakata (PMNS) matrix defines the unitary transformation that connects the flavor and mass eigenstate bases~\cite{Maki:1962lba, Pontecorvo:1957qd, ParticleDataGroup:2024cfk}.
Observations of neutrino oscillations from solar~\cite{Davis:1968cp, Bahcall:1976zz, GALLEX:1994rym, SAGE:1994ctc, Super-Kamiokande:1998qwk, SNO:2001kpb, Borexino:2008dzn}, atmospheric~\cite{Super-Kamiokande:1998kpq, MACRO:2001fie, Soudan2:2003qqa, IceCube:2019dqi, ANTARES:2018rtf}, accelerator~\cite{K2K:2006yov, MINOS:2014rjg, MINOS:2020llm, OPERA:2018nar, Rubbia:2011ft, T2K:2011ypd, NOvA:2017abs}, and reactor~\cite{KamLAND:2002uet, DoubleChooz:2011ymz, DayaBay:2012fng, RENO:2012mkc, JUNO:2021vlw} sources enable measurements of squared mass differences through transition probability and thus determine the mass-squared differences~\cite{Esteban:2024eli,nu-fit2024}
\begin{align}
    \Delta m_{21}^2 & \equiv m_2^2 - m_1^2 \simeq 7.5 \times 10^{-5}\,\mathrm{eV}^2, \label{eq1}\\
    |\Delta m_{31}^2 | & \equiv |m_3^2 - m_1^2 | \simeq 2.5 \times 10^{-3}\,\mathrm{eV}^2. \label{eq2}
\end{align}
Two distinct orderings of the neutrino mass eigenstates are recognized: the normal hierarchy (NH), defined by $m_1<m_2<m_3$ and a positive $\Delta m_{31}^2$, and the inverted hierarchy (IH), characterized by $m_3<m_1<m_2$ with a negative $\Delta m_{31}^2$. However, the oscillation experiments have not been able to resolve the mass hierarchy, nor do they determine the absolute scale of neutrino mass~\cite{ParticleDataGroup:2024cfk}. Future double beta decay experiments (e.g. Project 8~\cite{Monreal:2009za}, nEXO~\cite{nEXO:2021ujk}, LEGEND~\cite{LEGEND:2021bnm}, and CUPID~\cite{CUPID:2022puj}) are expected to further constrain the neutrino mass scales.

Current cosmological observations provide complementary constraints on the neutrino mass scale. In the early universe, neutrinos were highly relativistic. However, as the cosmos expanded and cooled, neutrino mass eigenstates with nonzero masses eventually became non-relativistic. This evolution leaves distinct imprints on cosmological observables: their free streaming suppresses small-scale matter clustering, while their energy density modifies the expansion history~\cite{Lesgourgues:2012uu, Wong:2011ip, TopicalConvenersKNAbazajianJECarlstromATLee:2013bxd, Lesgourgues:2014zoa}. These effects are detectable in the anisotropy of the cosmic microwave background (CMB)~\cite{Planck:2018vyg} and in the full-shape of the galaxy power spectrum~\cite{DESI:2025ejh}. Consequently, cosmological data, particularly from CMB measurements and large-scale structure surveys, can constrain the sum of the neutrino masses, denoted as $\sum m_\nu = m_1 + m_2 + m_3$, often with a sensitivity that surpasses current laboratory limits~\cite{ParticleDataGroup:2024cfk}. Recent results from DESI DR2 combined with CMB data yield an upper limit of $\sum m_\nu < 0.0642\,\mathrm{eV}$ at 95\% confidence level (C.L.)~\cite{DESI:2025ejh,DESI:2024mwx}.

Cosmological constraints on the neutrino mass are inherently model-dependent. This dependence manifests in two main aspects. First, the assumed background cosmological model can reshape observable quantities and therefore affect the inferred neutrino mass constraints. Constraints on neutrino mass within various cosmological models have been widely investigated in the literature, with comprehensive discussions available in Refs.~\cite{Sasao:2024qnp, Allali:2024aiv, Du:2024pai, Shao:2024mag, Loverde:2024nfi, Du:2025iow, Wang:2025zuo, RoyChoudhury:2025dhe,Zhang:2026yxa,Zhou:2026dti,Li:2026ldf,Feng:2026pzs}. It is worth noting that the standard $\Lambda$CDM model may not represent a fully consistent description of the Universe. For example, several observational tensions have emerged in recent years, including the Hubble tension and possible indications of dynamical dark energy, suggesting that a more complete cosmological framework may still be lacking.

The so-called Hubble tension refers to the discrepancy between the local distance ladder measurement of the Hubble constant ($H_0 = 73.17 \pm 0.86\;{\rm km\;s^{-1}\;Mpc^{-1}}$) from SH0ES~\cite{Breuval:2024lsv}, and the value inferred from CMB observations ($H_0 = 67.27 \pm 0.60\;{\rm km\;s^{-1}\;Mpc^{-1}}$) from Planck 2018~\cite{Planck:2018vyg},  assuming the $\Lambda$CDM framework. To derive more reliable neutrino mass constraints, it is therefore desirable to perform analyses within a cosmological framework capable of alleviating this tension, such as models involving early dark energy (EDE)~\cite{Poulin:2018dzj, Poulin:2018cxd, Lin:2019qug, Niedermann:2019olb, Ye:2020btb, Karwal:2021vpk, Poulin:2023lkg}. 

Another notable deviation from the $\Lambda$CDM scenario arises from recent observational indications of dynamical dark energy. In particular, the combination of DESI BAO, CMB, and DES Y5 data indicates a preference for dynamical dark energy at a significance level exceeding $3\sigma$ within $w_0w_a$CDM model, where the dark energy is parameterized as
\begin{equation}
     w(a) = w_0 + w_a(1-a).
\end{equation} 
Since the properties of dark energy can influence cosmological observables and their degeneracies with neutrino parameters, the inferred constraints on neutrino masses may depend on the underlying cosmological model~\cite{Barua:2025adv, Nair:2025uyn, Feng:2026pzs}. In this work, we consider the $w_0w_a$CDM model as an extension of the baseline $\Lambda$CDM model.

However, the preference for dynamical dark energy becomes less significant when cosmological models are required to accommodate a higher value of $H_0$. As shown in Ref.~\cite{Pang:2025lvh}, this effect arises in models that simultaneously incorporate an EDE component and a dynamical late-time dark energy sector, which is referred as the $w_0w_a$CDM+EDE model. These findings suggest that current observational evidence for dynamical dark energy remains inconclusive. We also adopt this $w_0w_a$CDM+EDE framework, in order to investigate neutrino mass constraints within a cosmological model that simultaneously allows for early dark energy and a dynamical late-time dark energy component.

On the other hand, cosmological neutrino mass constraints are also sensitive to the assumed neutrino mass hierarchy \cite{Huang:2015wrx,Xu:2016ddc}. A common simplification in cosmological analyses is to assume a fully degenerate mass spectrum ($m_1 = m_2 = m_3$). Alternatively, cosmological data can be analyzed while fixing the mass splittings according to results from neutrino oscillation experiments (Eqs.~\eqref{eq1} and \eqref{eq2}). For example, combining Planck CMB and DESI BAO observations with priors on the neutrino mass splittings yields $ m_{\rm lightest} < 0.023$ eV for the normal hierarchy (NH) and $ m_{\rm lightest} < 0.024$ eV for the inverted hierarchy (IH)~\cite{DESI:2025ejh}. Alternatively, this approach can be reversed: by determining cosmological constraints on neutrino mass, it is possible to directly derive the mass-squared differences from the cosmological data. This method allows us to examine the consistency between the neutrino mass splittings inferred from current cosmological observations and those measured by oscillation experiments.

The article is organized as follows: \Sec{data_method} describes the observational datasets and analysis methods utilized in our study. 
\Sec{results} presents the main results derived from our analysis.
Finally, \Sec{discussion} provides a comprehensive discussion of our results and their implications.

\section{Data and Methodology}\label{data_method}
We primarily constrain neutrino mass through joint analyses of CMB and BAO data. The datasets utilized in this analysis include:
\begin{itemize}
    \item P-ACT: This dataset combines the likelihoods from multi-frequency observation of ACT DR6 \texttt{MFLike}\footnote{\url{https://github.com/ACTCollaboration/act_dr6_mflike}} with a subset of Planck data~\cite{Planck:2019nip, Pagano:2019tci}, following the methodology in Ref.~\cite{ACT:2025fju}. 
    \item CMB lensing: We consider the combination of lensing measurements from ACT DR6~\cite{ACT:2023dou} and Planck PR4~\cite{Carron:2022eyg}, collectively denoted by L.
    \item BAO: We employ the BAO data from DESI DR2 presented in~\cite{DESI:2025zgx}.
    \item SH0ES: This includes local distance ladder measurements of $H_0$ reported by SH0ES collaboration, $H_0 = 73.17 \pm 0.86\;{\rm km\;s^{-1}\;Mpc^{-1}}$~\cite{Breuval:2024lsv}.
\end{itemize}

We adopt the $\Lambda$CDM model as our baseline cosmological model and constrain neutrino masses using the combination of P-ACT + CMB lensing + BAO (denoted as P-ACT-LB). 

For a consistent analysis with P-ACT + CMB lensing + BAO + SH0ES datasets (referred to as P-ACT-LB-$H_0$), we incorporate an EDE component modeled as an axion-like scalar field~\cite{Poulin:2018dzj, Poulin:2018cxd}. This model introduces an additional scalar field $\phi$, characterized by a potential given by 
\begin{equation}
    V(\phi) = m^2 f^2 [1 - \cos(\phi/f)]^3,
\end{equation}
where $m$ represents the mass of the scalar field and $f$ denotes the axion decay constant. In this context, this field behaves as a form of dark energy in the early universe. The scalar field $\phi$ rolls down its potential at a critical redshift $z_c$, contributing a fractional energy density denoted as $f_{\mathrm{EDE}}$ during that epoch before oscillating around the minimum of its potential and rapidly redshifting away. Through this dynamical evolution process, EDE effectively reduces the sound horizon at recombination ($r_s$), while remaining consistent with CMB constraints on angular sound horizon ($\theta_s$). This mechanism facilitates a higher inferred value of the Hubble constant. The model incorporating EDE component is referred to as $\Lambda$CDM+EDE. 
To allow for a dynamical dark energy equation of state described by $w_0w_a$ parameterization, we adopt the $w_0w_a$CDM and $w_0w_a$CDM+EDE models.

The cosmological parameters of each model, together with their adopted flat priors, are summarized in Table~\ref{tab:prior_models}. The baseline parameter set of $\Lambda$CDM consists of $\{\log(10^{10} A_\mathrm{s}),\ \allowbreak n_\mathrm{s},\ \allowbreak \theta_\mathrm{MC},\ \allowbreak \Omega_\mathrm{b} h^2,\ \allowbreak \Omega_\mathrm{c} h^2,\ \allowbreak \tau_\mathrm{reio}\}$. The $w_0w_a$CDM model extends the $\Lambda$CDM framework by introducing two additional dark energy parameters, $\{w_0,\ \allowbreak w_a\}$. The $\Lambda$CDM+EDE and $w_0w_a$CDM+EDE models further extend $\Lambda$CDM and $w_0w_a$CDM models, respectively, by introducing EDE parameters $\{f_{\mathrm{EDE}},\ \allowbreak \log_{10}z_c,\ \allowbreak \theta_i\}$.

In addition to these cosmological parameters, the neutrino sector is parameterized by two mass eigenstates, $(m_1, m_3)$, which are included in all models.
Depending on the assumed hierarchy, these correspond to either the lightest or the heaviest neutrino mass eigenstates. Since $\Delta m_{21}^2$ is much smaller than $\Delta m_{31}^2$, the mass of the intermediate eigenstate, $m_2$, is determined using the mass-squared splitting $\Delta m_{21}^2$ measured in neutrino oscillation experiments (see Eq.~\eqref{eq1}), and then $m_2$ can be expressed as
\begin{equation}
    m_2 = \sqrt{m_1^2 + \Delta m_{21}^2}.
\end{equation}
The remaining mass-squared splitting, $\Delta m_{31}^2$, is then derived by 
\begin{equation}
    \Delta m_{31}^2 = m_3^2 - m_1^2,
\end{equation}
where a positive value of $\Delta m_{31}^2>0$ corresponds to NH, while a negative value, $\Delta m_{31}^2<0$, indicates IH.

\begin{table}[!htbp]
    \centering
    \begin{tabular} {l  l  l  }
        \hline
         Model & Parameter &  Prior\\
        \hline
        
        $\Lambda$CDM & {$\log(10^{10} A_\mathrm{s})$}
        & $\mathcal{U}[2.6, 3.5]$\\
        
        & {$n_\mathrm{s}   $}
        & $\mathcal{U}[0.9, 1.1]$\\
        
        & {$\theta_\mathrm{MC} $}
        & $\mathcal{U}[0.01038, 0.01044]$\\
        
        & {$\Omega_\mathrm{b} h^2$}
        & $\mathcal{U}[0.017, 0.027]$\\
        
        & {$\Omega_\mathrm{c} h^2$}
        & $\mathcal{U}[0.09, 0.15]$\\
        
        & {$\tau_\mathrm{reio}$}
        & $\mathcal{U}[0.0, 0.1]$\\
    
        \hline
        
        $w_0w_a$CDM & {$w_0$}
        & $\mathcal{U}[-3.0, 1.0]$\\
        
        & {$w_a$}
        & $\mathcal{U}[-3.0, 2.0]$\\
        
        \hline
        
        +EDE & {$f_{\mathrm{EDE}}$}
        & $\mathcal{U}[0.001, 0.5]$\\
        
        & {$\log_{10}z_c   $}
        & $\mathcal{U}[3.0, 4.3]$\\
        
        & {$\theta_i $}
        & $\mathcal{U}[0.1, 3.1]$\\
        
        \hline

        Neutrino sector & {$m_1\ [\mathrm{eV}]$}
        & $\mathcal{U}[0.0, 0.5]$\\
        
        & {$m_3\ [\mathrm{eV}]$}
        & $\mathcal{U}[0.0, 0.5]$\\
        
        \hline
    \end{tabular}
    \caption{Cosmological model parameters and their adopted flat prior ranges in the analysis.}
    \label{tab:prior_models}
\end{table}

We summarize the cosmological models analyzed in this work, together with the corresponding data combinations, as follows:
\begin{itemize}
    \item $\nu_{1,3}\Lambda$CDM: P-ACT-LB,
    \item $\nu_{1,3}w_0w_a$CDM: P-ACT-LB,
    \item $\nu_{1,3}\Lambda$CDM+EDE: P-ACT-LB-$H_0$,
    \item $\nu_{1,3}w_0w_a$CDM+EDE: P-ACT-LB-$H_0$.
\end{itemize}

We perform Markov Chain Monte Carlo (MCMC) sampling using the \texttt{cobaya}~\cite{Torrado:2020dgo}, with theoretical predictions derived from $\Lambda$CDM model calculated through the \texttt{camb}~\cite{Lewis:1999bs} Boltzmann solver. Additionally, calculations for the $\nu_{1,3}\Lambda$CDM+EDE and $\nu_{1,3}w_0w_a$CDM+EDE model are performed using the \texttt{class\_ede} code. The MCMC chains are considered to have converged according to the Gelman-Rubin criterion, specifically when $R-1<0.05$~\cite{Gelman:1992zz}.  

\section{Constraints on the neutrino mass hierarchy}\label{results}
\begin{figure}[!h]
    \centering
        \includegraphics[width=0.48\textwidth]{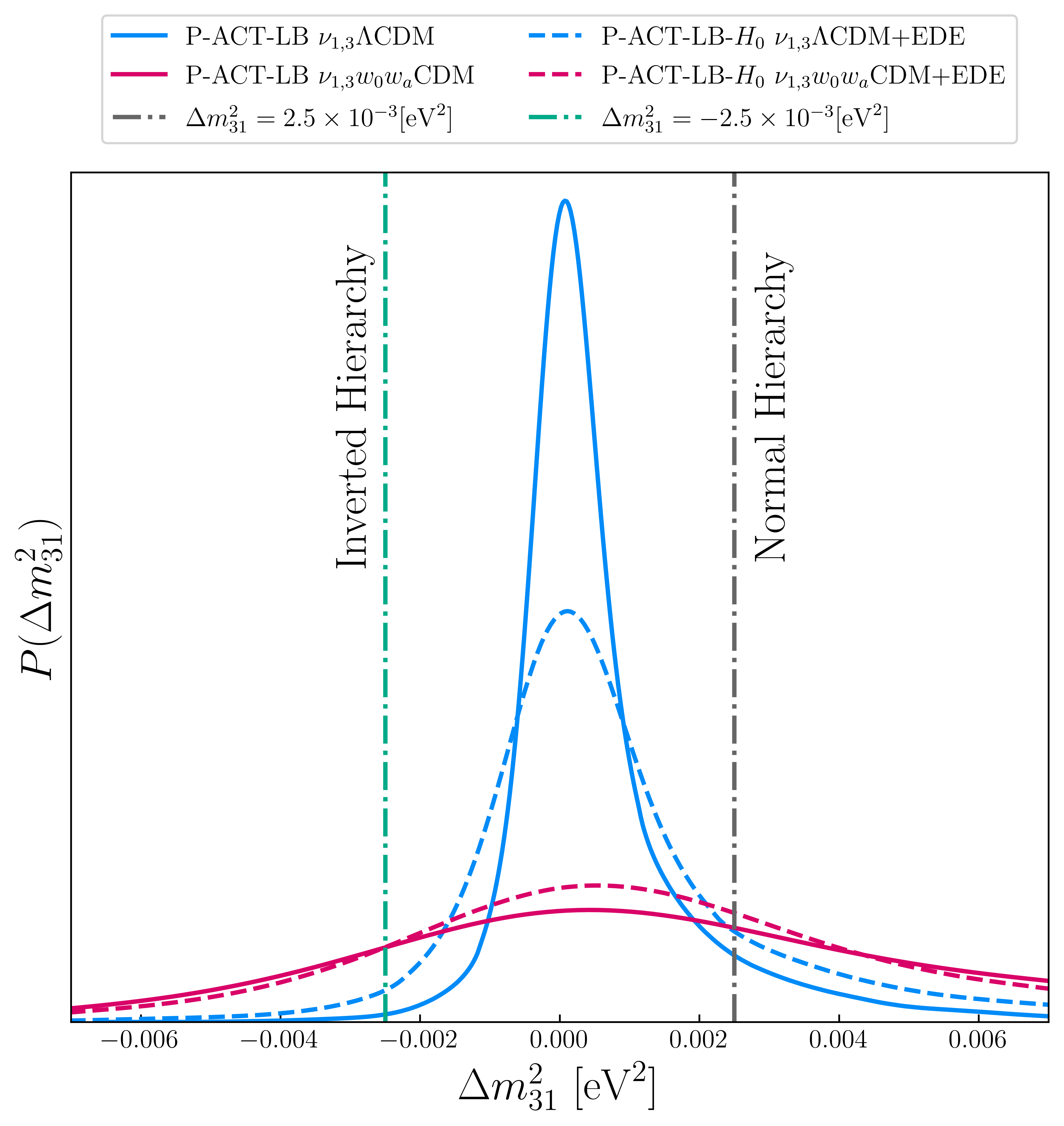}
    \caption{\raggedright 1D posterior distribution of $\Delta m_{31}^2$ in a 2-parameter model. The gray dashed lines represent the values of $|\Delta m_{31}^2|$ as measured by neutrino oscillation experiment.}
    \label{fig:Delta_m31_sq_m1_m3}
\end{figure}
\begin{figure*}[!tb]
    \centering
\subfloat[\label{fig:a}]{
        \includegraphics[width=0.45\textwidth]{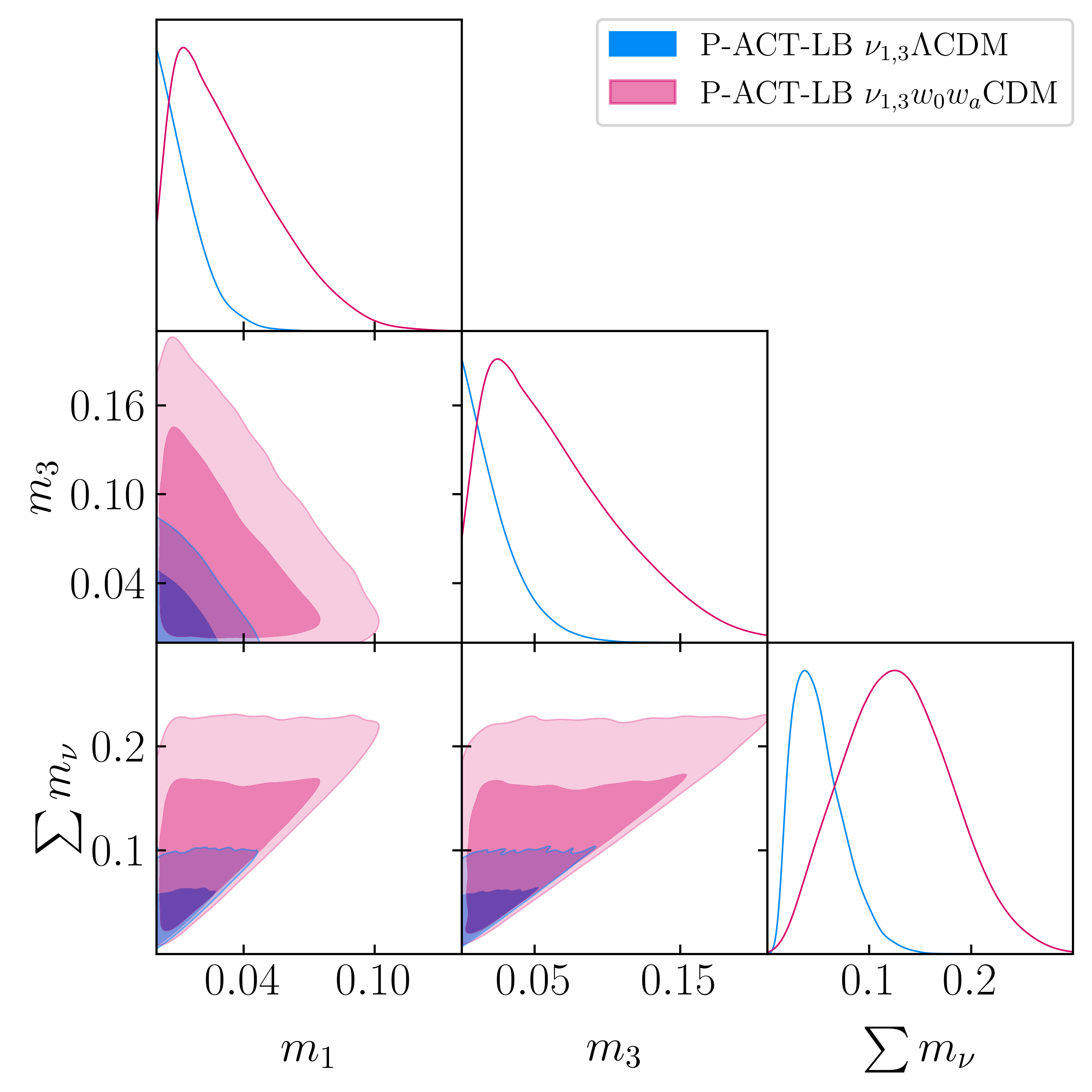}}
\subfloat[\label{fig:b}]{
        \includegraphics[width=0.45\textwidth]{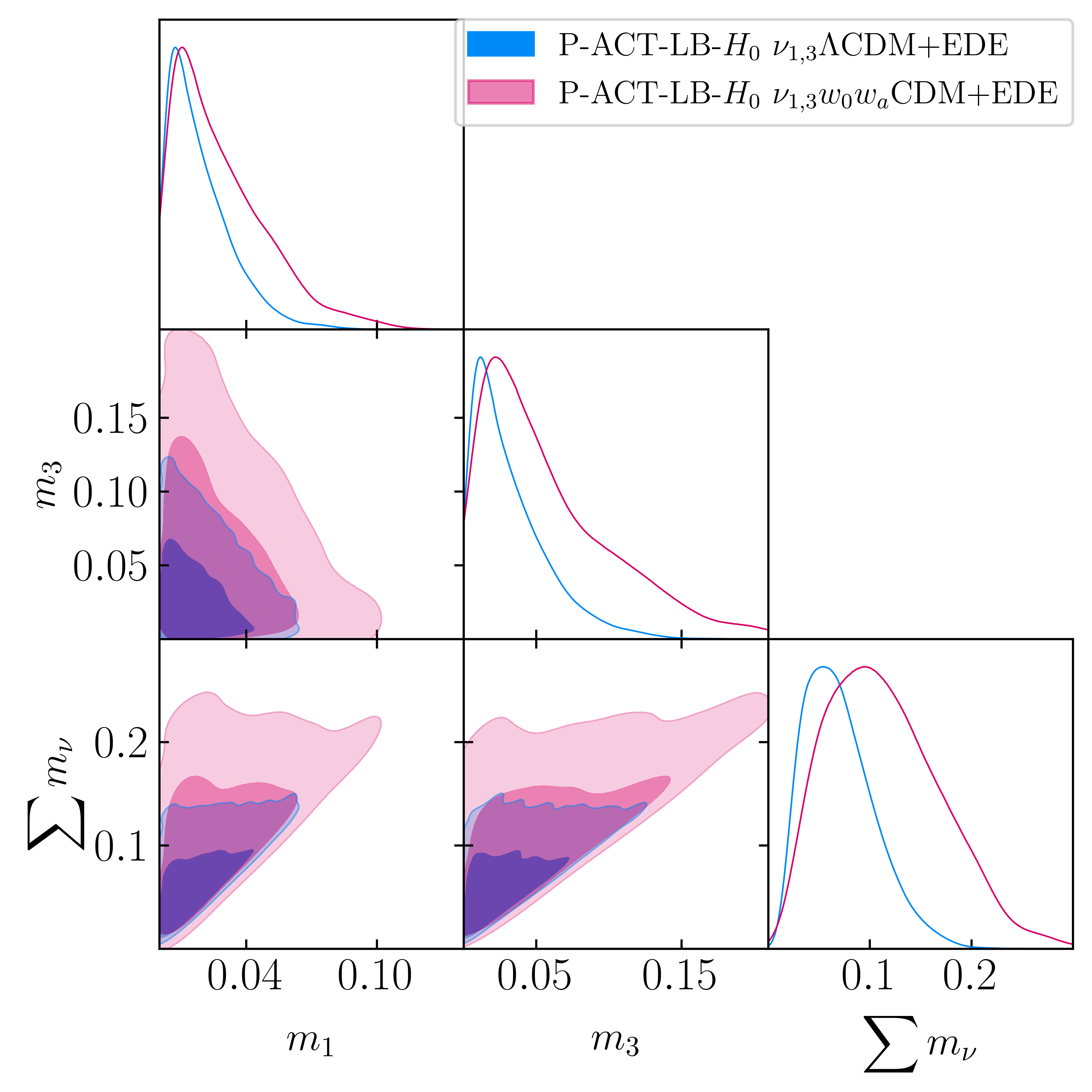}}
    \caption{\raggedright The corner plots showing the 1D and 2D marginalized posterior distribution of $m_1$, $m_3$ and $\sum m_\nu$. Left panel (a): Using P-ACT-LB within $\nu_{1,3}\Lambda$CDM and $\nu_{1,3}w_0w_a$CDM models. Right panel (b): Using P-ACT-LB-$H_0$ within $\nu_{1,3}\Lambda$CDM+EDE and $\nu_{1,3}w_0w_a$CDM+EDE models.}
    \label{fig:mnu_2D}
\end{figure*}
\renewcommand{\arraystretch}{1.5}
\begin{table*}[!tb]
    \centering
    \doublerulesep 0.1pt \tabcolsep 10pt
    \begin{tabular} {l  l  l  l  l}
        \hline
         Cosmological model & $\sum m_\nu [\mathrm{eV}]$ &  $\Delta m_{31}^2 [10^{-3}\mathrm{eV}^2]$ & $\Delta m_{31}^2 / |\Delta m_{31,\mathrm{exp}}^2|$ & Baseline $\chi^2_{\mathrm{MAP}}$ \\
        \hline
        
        $\nu_{1,3}\Lambda$CDM 
        & $0.051^{+0.014}_{-0.032}   $
        & ${0.0767^{+0.903}_{-0.728}}$
        & ${0.0307^{+0.361}_{-0.291}}$
        & 6552.682\\
    
        \hline
        
        $\nu_{1,3}w_0w_a$CDM 
        & $0.129^{+0.049}_{-0.058}   $
        & ${0.412^{+7.18}_{-4.97}}$
        & ${0.165^{+2.87}_{-1.99}}$
        & 6551.293\\
        
        \hline
        
        $\nu_{1,3}\Lambda$CDM+EDE 
        & $0.070^{+0.022}_{-0.044}   $
        & ${0.111^{+1.8}_{-1.47}}$
        & ${0.0443^{+0.721}_{-0.588}}$
        & 6552.620\\
        
        \hline
        
        $\nu_{1,3}w_0w_a$CDM+EDE 
        & $0.114^{+0.041}_{-0.071}   $
        & ${0.586^{+5.62}_{-4.53}}$
        & ${0.235^{+2.25}_{-1.81}}$
        & 6554.361\\
        
        \hline
    \end{tabular}
    \caption{\raggedright Marginalized constraints and $\chi^2_{\mathrm{MAP}}$. 
    Posterior means for $M_\nu=\sum m_\nu$ and estimated marginalized posterior modes for the signed atmospheric splitting $\Delta m_{31}^2$ and its normalized value, with their corresponding asymmetric credible intervals.
    }
    \label{tab:tab_nu_parameters}
\end{table*}
\begin{table*}[!tb]
  \centering
  \doublerulesep 0.1pt \tabcolsep 10pt
  \begin{tabular}{l l l l l l l l}
    \hline
    Cosmological model 
    & NH $\chi^2_{\mathrm{MAP}}$ & IH $\chi^2_{\mathrm{MAP}}$ 
    & NH $Q_{\mathrm{DMAP}}$ & IH $Q_{\mathrm{DMAP}}$ & NH $\sqrt{Q_{\mathrm{DMAP}}}$ ($\sigma$) & IH $\sqrt{Q_{\mathrm{DMAP}}}$ ($\sigma$)\\
    \hline
    $\nu_{1,3}\Lambda$CDM 
    & 6556.566 & 6562.662 
    & 3.885 & 9.980 & 1.97 & 3.16\\
    \hline
    $\nu_{1,3}w_0w_a$CDM 
    & 6551.385 & 6551.578 
    & 0.092 & 0.285 & 0.30 & 0.53\\
    \hline
    $\nu_{1,3}\Lambda$CDM+EDE
    & 6554.752 & 6556.895 
    & 2.133 & 4.276 & 1.46 & 2.07\\
    \hline
    $\nu_{1,3}w_0w_a$CDM+EDE
    & 6554.707 & 6556.113 
    & 0.346 & 1.752 & 0.59 & 1.32\\
    \hline
  \end{tabular}
  \caption{\raggedright Cosmological $\chi_{\mathrm{MAP}}^{2}$ evaluated at the baseline and exact-splitting posterior MAP points, together with the resulting goodness-of-fit loss $Q_{\mathrm{DMAP}}$.}
    \label{tab:chi_2_MAP}
\end{table*}

Using the methodology outlined in the preceding section, we now present the cosmological constraints on the neutrino mass hierarchy. The primary result of this work is a direct constraint on the neutrino mass-squared difference obtained without imposing any prior assumption on the neutrino mass hierarchy. The one-dimensional (1D) posterior distribution of $\Delta m_{31}^2$ is illustrated in \Fig{fig:Delta_m31_sq_m1_m3}. Furthermore, \Fig{fig:mnu_2D} displays both the 1D posterior distributions and 2D marginalized posteriors of $m_1$, $m_3$ and $\sum m_\nu$.

The mean values and corresponding $\pm 1\sigma$ confidence intervals of the parameters $\Delta m_{31}^2$ and $\sum m_\nu$ are summarized in \Table{tab:tab_nu_parameters}. 
The marginalized distributions of $\Delta m_{31}^2$ exhibit extended, asymmetric tails, so the posterior mean need not be representative of the location of the density maximum. To characterize the central peak, we quote the estimated mode of the one-dimensional marginalized posterior for $\Delta m_{31}^2$ and for its normalized counterpart, $\Delta m_{31}^2/\lvert\Delta m_{31,\mathrm{exp}}^2\rvert$, where the denominator is the fixed atmospheric reference scale $|\Delta m_{31,\mathrm{exp}}^2|$. The quoted asymmetric uncertainties are expressed as offsets from the respective central estimates to the endpoints of the marginalized credible intervals (nominally 68\%).

\section{Consistency with Neutrino Oscillation Data}

To assess the compatibility of the required atmospheric splitting with the cosmological fit, we employ the difference-of-maximum-a-posteriori (DMAP) goodness-of-fit statistic~\cite{Raveri:2018wln}. 
Let $\hat{\boldsymbol{\theta}}_0$ denote the baseline maximum a posteriori (MAP) point and $\hat{\boldsymbol{\theta}}_h$ the MAP point subject to the neutrino mass hierarchy $h$, $h \in \{\mathrm{NH},\,\mathrm{IH}\}$. 
We define
\begin{equation}
    Q_{\mathrm{DMAP}} = \chi^2_{\mathrm{MAP}}(\hat{\boldsymbol{\theta}}_h) - 
    \chi^2_{\mathrm{MAP}}(\hat{\boldsymbol{\theta}}_{0}).
\end{equation}
This quantity measures the change in the cosmological likelihood evaluated at the preferred posterior points when the atmospheric splitting is fixed. A larger positive $Q_{\mathrm{DMAP}}$ value indicates a greater loss of cosmological fit quality under the corresponding constraint. We can convert $Q_{\mathrm{DMAP}}$ value to the tension in units of $\sigma$ using $Z=\sqrt{Q_{\mathrm{DMAP}}}$. This conversion would give the two-sided Gaussian significance for a statistic distributed as $\chi^2$ with one degree of freedom. 

The MAP evaluations are carried out using the cosmological likelihood and optimization infrastructure of \texttt{cobaya}, with the derivative-free \texttt{BOBYQA} minimizer~\cite{Cartis:2018xum}. For each model, we first obtain a baseline fit without an oscillation constraint on $\Delta m_{31}^{2}$. We then perform separate NH and IH fits by fixing $\Delta m_{31}^{2}=+2.50\times10^{-3}\,\mathrm{eV}^{2}$ for NH and $\Delta m_{31}^{2}=-2.50\times10^{-3}\,\mathrm{eV}^{2}$ for IH.

\Table{tab:tab_nu_parameters} reports the cosmological $\chi^2$ values evaluated at the baseline and exact-splitting MAP points, while \Table{tab:chi_2_MAP} gives the corresponding goodness-of-fit losses $Q_{\mathrm{DMAP}}$. 

The largest fit penalties are obtained in $\Lambda$CDM. Fixing the atmospheric splitting gives $Q_{\mathrm{DMAP}}=3.885$ in NH and $9.980$ in IH. These penalties correspond to nominal tension indicators of $1.97\sigma$ and $3.16\sigma$ for NH and IH, respectively. 
In $\nu_{1,3}w_0w_a$CDM, the corresponding values are $Q_{\mathrm{DMAP}}=0.092$ for NH and $0.285$ for IH.

A more moderate reduction of fit penalty is found for $\nu_{1,3}\Lambda$CDM+EDE, where $Q_{\mathrm{DMAP}}=2.133$ for NH and $4.276$ for IH. 
The combined $\nu_{1,3}w_0w_a$CDM+EDE model yields $Q_{\mathrm{DMAP}}=0.346$ in NH and $1.752$ in IH. These values are substantially below the $\nu_{1,3}\Lambda$CDM results, but are larger than those obtained in $\nu_{1,3}w_0w_a$CDM without EDE.

\section{Discussion}\label{discussion}
We constrain the neutrino mass-squared difference $\Delta m_{31}^2$ without imposing any prior assumption on the neutrino mass hierarchy. Our results show that the posterior distribution of $\Delta m_{31}^2$ peaks near zero under current cosmological data constraints. 
This behavior indicates that current cosmological data prefer a nearly degenerate configuration for the mass eigenstates $m_1$ and $m_3$, arising from the limited sensitivity of present cosmological observations to individual neutrino masses. 

In practice, cosmological datasets mainly provide upper bounds on $m_1$ and $m_3$. Since both parameters are tightly constrained to small values, the data lack the resolving power to distinguish their difference with high precision~\cite{Archidiacono:2020dvx}. As a result, the inferred cosmological constraint naturally favors values of $\Delta m_{31}^2$ close to zero.

The most striking feature of \Fig{fig:Delta_m31_sq_m1_m3} is the pronounced concentration of the $\nu_{1,3}\Lambda$CDM posterior around $\Delta m_{31}^{2}\simeq0$. The posterior is also asymmetric, exhibiting a more extended tail towards positive values of $\Delta m_{31}^{2}$ than towards negative values. Both oscillation-motivated splittings lie away from the peak of the distribution, with the IH value located in a region of particularly low posterior density. Thus, within the adopted cosmological model and mass parametrization, the cosmological data favor a small atmospheric mass-squared splitting, rather than either of the two representative values inferred from oscillation experiments. 

The posterior distributions change appreciably when extensions to the standard cosmological model are considered. For $\nu_{1,3}\Lambda$CDM+EDE, the distribution is visibly broader and less sharply peaked around zero than its $\nu_{1,3}\Lambda$CDM counterpart. A considerably more substantial broadening of the $\Delta m_{31}^2$ posterior is found in $\nu_{1,3}w_0w_a$CDM.  However, the posterior of the combined $\nu_{1,3}w_0w_a$CDM+EDE scenario appears somewhat more concentrated around its central region than that of $\nu_{1,3}w_0w_a$CDM alone, while remaining considerably broader than either of the displayed models with a cosmological constant at late times.

When considering the fit penalty associated with the oscillation-motivated atmospheric splitting, we find that imposing the atmospheric mass splitting gives $Q_{\mathrm{DMAP}}=3.885$ and $9.980$ for NH and IH, corresponding to nominal tension indicators of $1.97\sigma$ and $3.16\sigma$, respectively, for $\nu_{1,3}\Lambda$CDM model. These values are consistent with the qualitative features of the marginalized posterior: the cosmological distribution is concentrated around a nearly vanishing splitting, and its negative-splitting tail is more strongly suppressed. In particular, the comparatively large fit penalty obtained for IH indicates that the low posterior density near the adopted negative splitting is accompanied by a deterioration of the cosmological likelihood at the constrained MAP.

The situation changes considerably in the $\nu_{1,3}w_0w_a$CDM model. We find $Q_{\mathrm{DMAP}}=0.092$ for NH and $0.285$ for IH, corresponding to nominal indicators of $0.30\sigma$ and $0.53\sigma$. The very small likelihood losses demonstrate, at the currently obtained MAP points, that imposing either oscillation-motivated splitting can be accommodated with little degradation of the cosmological fit. Taken together with the broad marginalized posterior, this result indicates that the apparent discrepancy found in $\nu_{1,3}\Lambda$CDM is strongly dependent on the assumed late-time cosmological evolution. The agreement between these two diagnostics is particularly informative: the extended range of allowed splitting values is accompanied by a reduction of the actual fit penalty, rather than being inferred solely from the width of the marginalized distribution.

The $\nu_{1,3}\Lambda$CDM+EDE analysis also yields smaller fit penalties than the baseline $\Lambda$CDM analysis, with 
$1.46\sigma$ and $2.07\sigma$ tension for NH and IH, respectively. This reduction is qualitatively consistent with the broadening of the corresponding posterior in \Fig{fig:Delta_m31_sq_m1_m3}. Nevertheless, the fit penalty remains larger for IH, for which the nominal tension indicator is still approximately $2.07\sigma$. Thus, the displayed $\nu_{1,3}\Lambda$CDM+EDE results show a partial reduction of the discrepancy, rather than the near absence of a fit penalty found in $\nu_{1,3}w_0w_a$CDM.

For the combined $\nu_{1,3}w_0w_a$CDM+EDE scenario, the tension values increase to 
$0.59\sigma$ and $1.32\sigma$
for NH and IH, respectively, relative to $\nu_{1,3}w_0w_a$CDM alone. This behavior is qualitatively consistent with the slightly more concentrated posterior of the combined scenario. The reduction in fit penalty associated with late-time dark-energy dynamics is therefore not further enhanced in the displayed combined analysis. 

With the future development of cosmology and particle physics experiments, it is expected that these measurement results will be further improved.

\textit{Acknowledgements.}
QGH is supported by the grants from NSFC (Grant No.~12475065, 12547110, 12447101) and the China Manned Space Program with grant no. CMS-CSST-2025-A01.  

\bibliography{refs}

@article{Zhang:2026yxa,
    author = "Zhang, Yi-Min and Li, Tian-Nuo and Du, Guo-Hong and Liu, Tonghua and Li, Xiaolei and Zhang, Jing-Fei and Zhang, Xin",
    title = "{Massive neutrinos meet emergent dark energy in light of DESI DR2}",
    eprint = "2612.04453",
    archivePrefix = "arXiv",
    primaryClass = "astro-ph.CO",
    month = "12",
    year = "2026"
}

@article{Zhou:2026dti,
    author = "Zhou, Sheng-Han and Li, Tian-Nuo and Du, Guo-Hong and Zhang, Yi-Min and Li, Zhao-Yu and Zhang, Jing-Fei and Zhang, Xin",
    title = "{Neutrino mass constraints in the Schwarzschild-de Sitter black-hole dark energy model with ACT DR6 and DESI DR2 data}",
    eprint = "2607.03183",
    archivePrefix = "arXiv",
    primaryClass = "astro-ph.CO",
    month = "7",
    year = "2026"
}

@article{Li:2026ldf,
    author = "Li, Hui and Du, Guo-Hong and Li, Tian-Nuo and Li, Hai-Li and Feng, Lu and Zhang, Jing-Fei and Zhang, Xin",
    title = "{Neutrino mass constraints in interacting dark energy models after DESI DR2}",
    eprint = "2606.05005",
    archivePrefix = "arXiv",
    primaryClass = "astro-ph.CO",
    month = "6",
    year = "2026"
}

@article{Feng:2026pzs,
    author = "Feng, Lu and Li, Tian-Nuo and Du, Guo-Hong and Zhang, Jing-Fei and Zhang, Xin",
    title = "{Measuring neutrino mass in light of ACT DR6 and DESI DR2}",
    eprint = "2603.10787",
    archivePrefix = "arXiv",
    primaryClass = "astro-ph.CO",
    doi = "10.1016/j.dark.2026.102296",
    journal = "Phys. Dark Univ.",
    volume = "52",
    pages = "102296",
    year = "2026"
}

@article{Huang:2015wrx,
    author = "Huang, Qing-Guo and Wang, Ke and Wang, Sai",
    title = "{Constraints on the neutrino mass and mass hierarchy from cosmological observations}",
    eprint = "1512.05899",
    archivePrefix = "arXiv",
    primaryClass = "astro-ph.CO",
    doi = "10.1140/epjc/s10052-016-4334-z",
    journal = "Eur. Phys. J. C",
    volume = "76",
    number = "9",
    pages = "489",
    year = "2016"
}

@article{Xu:2016ddc,
    author = "Xu, Lixin and Huang, Qing-Guo",
    title = "{Detecting the Neutrinos Mass Hierarchy from Cosmological Data}",
    eprint = "1611.05178",
    archivePrefix = "arXiv",
    primaryClass = "astro-ph.CO",
    doi = "10.1007/s11433-017-9125-0",
    journal = "Sci. China Phys. Mech. Astron.",
    volume = "61",
    number = "3",
    pages = "039521",
    year = "2018"
}

@article{Planck:2018vyg,
    author = "Aghanim, N. and others",
    collaboration = "Planck",
    title = "{Planck 2018 results. VI. Cosmological parameters}",
    eprint = "1807.06209",
    archivePrefix = "arXiv",
    primaryClass = "astro-ph.CO",
    doi = "10.1051/0004-6361/201833910",
    journal = "Astron. Astrophys.",
    volume = "641",
    pages = "A6",
    year = "2020",
    note = "[Erratum: Astron.Astrophys. 652, C4 (2021)]"
}

@article{Pagano:2019tci,
    author = "Pagano, L. and Delouis, J. -M. and Mottet, S. and Puget, J. -L. and Vibert, L.",
    title = "{Reionization optical depth determination from Planck HFI data with ten percent accuracy}",
    eprint = "1908.09856",
    archivePrefix = "arXiv",
    primaryClass = "astro-ph.CO",
    doi = "10.1051/0004-6361/201936630",
    journal = "Astron. Astrophys.",
    volume = "635",
    pages = "A99",
    year = "2020"
}

@article{Planck:2019nip,
    author = "Aghanim, N. and others",
    collaboration = "Planck",
    title = "{Planck 2018 results. V. CMB power spectra and likelihoods}",
    eprint = "1907.12875",
    archivePrefix = "arXiv",
    primaryClass = "astro-ph.CO",
    doi = "10.1051/0004-6361/201936386",
    journal = "Astron. Astrophys.",
    volume = "641",
    pages = "A5",
    year = "2020"
}

@article{Carron:2022eyg,
    author = "Carron, Julien and Mirmelstein, Mark and Lewis, Antony",
    title = "{CMB lensing from Planck PR4~maps}",
    eprint = "2206.07773",
    archivePrefix = "arXiv",
    primaryClass = "astro-ph.CO",
    doi = "10.1088/1475-7516/2022/09/039",
    journal = "JCAP",
    volume = "09",
    pages = "039",
    year = "2022"
}

@article{ACT:2023dou,
    author = "Qu, Frank J. and others",
    collaboration = "ACT",
    title = "{The Atacama Cosmology Telescope: A Measurement of the DR6 CMB Lensing Power Spectrum and Its Implications for Structure Growth}",
    eprint = "2304.05202",
    archivePrefix = "arXiv",
    primaryClass = "astro-ph.CO",
    reportNumber = "FERMILAB-PUB-23-237-PPD, FERMILAB-PUB-23-237-PPD",
    doi = "10.3847/1538-4357/acfe06",
    journal = "Astrophys. J.",
    volume = "962",
    number = "2",
    pages = "112",
    year = "2024"
}

@article{ACT:2025fju,
    author = "Louis, Thibaut and others",
    collaboration = "ACT",
    title = "{The Atacama Cosmology Telescope: DR6 Power Spectra, Likelihoods and $\Lambda$CDM Parameters}",
    eprint = "2503.14452",
    archivePrefix = "arXiv",
    primaryClass = "astro-ph.CO",
    reportNumber = "FERMILAB-PUB-25-0071-PPD",
    month = "3",
    year = "2025"
}

@article{DESI:2024mwx,
    author = "Adame, A. G. and others",
    collaboration = "DESI",
    title = "{DESI 2024 VI: cosmological constraints from the measurements of baryon acoustic oscillations}",
    eprint = "2404.03002",
    archivePrefix = "arXiv",
    primaryClass = "astro-ph.CO",
    reportNumber = "FERMILAB-PUB-24-0154-PPD",
    doi = "10.1088/1475-7516/2025/02/021",
    journal = "JCAP",
    volume = "02",
    pages = "021",
    year = "2025"
}

@article{DESI:2025zgx,
    author = "Abdul Karim, M. and others",
    collaboration = "DESI",
    title = "{DESI DR2 Results II: Measurements of Baryon Acoustic Oscillations and Cosmological Constraints}",
    eprint = "2503.14738",
    archivePrefix = "arXiv",
    primaryClass = "astro-ph.CO",
    reportNumber = "FERMILAB-PUB-25-0169-PPD",
    month = "3",
    year = "2025"
}

@article{DESI:2025ejh,
    author = "Elbers, W. and others",
    collaboration = "DESI",
    title = "{Constraints on Neutrino Physics from DESI DR2 BAO and DR1 Full Shape}",
    eprint = "2503.14744",
    archivePrefix = "arXiv",
    primaryClass = "astro-ph.CO",
    reportNumber = "FERMILAB-PUB-25-0168-PPD",
    month = "3",
    year = "2025"
}

@article{Sasao:2024qnp,
    author = "Sasao, N. and Yoshimura, M. and Tanaka, M.",
    title = "{Implications of neutrino species number and summed mass measurements in cosmological observations}",
    eprint = "2405.17760",
    archivePrefix = "arXiv",
    primaryClass = "hep-ph",
    doi = "10.1088/1475-7516/2024/10/012",
    journal = "JCAP",
    volume = "10",
    pages = "012",
    year = "2024"
}

@article{Allali:2024aiv,
    author = "Allali, Itamar J. and Notari, Alessio",
    title = "{Neutrino mass bounds from DESI 2024 are relaxed by Planck PR4 and cosmological supernovae}",
    eprint = "2406.14554",
    archivePrefix = "arXiv",
    primaryClass = "astro-ph.CO",
    doi = "10.1088/1475-7516/2024/12/020",
    journal = "JCAP",
    volume = "12",
    pages = "020",
    year = "2024"
}

@article{Du:2024pai,
    author = "Du, Guo-Hong and Wu, Peng-Ju and Li, Tian-Nuo and Zhang, Xin",
    title = "{Impacts of dark energy on weighing neutrinos after DESI BAO}",
    eprint = "2407.15640",
    archivePrefix = "arXiv",
    primaryClass = "astro-ph.CO",
    doi = "10.1140/epjc/s10052-025-14094-0",
    journal = "Eur. Phys. J. C",
    volume = "85",
    number = "4",
    pages = "392",
    year = "2025"
}

@article{Shao:2024mag,
    author = "Shao, Helen and Givans, Jahmour J. and Dunkley, Jo and Madhavacheril, Mathew and Qu, Frank J. and Farren, Gerrit and Sherwin, Blake",
    title = "{Cosmological limits on the neutrino mass sum for beyond-{\ensuremath{\Lambda}}CDM models}",
    eprint = "2409.02295",
    archivePrefix = "arXiv",
    primaryClass = "astro-ph.CO",
    doi = "10.1103/PhysRevD.111.083535",
    journal = "Phys. Rev. D",
    volume = "111",
    number = "8",
    pages = "083535",
    year = "2025"
}

@article{Loverde:2024nfi,
    author = "Loverde, Marilena and Weiner, Zachary J.",
    title = "{Massive neutrinos and cosmic composition}",
    eprint = "2410.00090",
    archivePrefix = "arXiv",
    primaryClass = "astro-ph.CO",
    doi = "10.1088/1475-7516/2024/12/048",
    journal = "JCAP",
    volume = "12",
    pages = "048",
    year = "2024"
}

@article{Du:2025iow,
    author = "Du, Guo-Hong and Li, Tian-Nuo and Wu, Peng-Ju and Feng, Lu and Zhou, Sheng-Han and Zhang, Jing-Fei and Zhang, Xin",
    title = "{Cosmological search for sterile neutrinos after DESI 2024}",
    eprint = "2501.10785",
    archivePrefix = "arXiv",
    primaryClass = "astro-ph.CO",
    month = "1",
    year = "2025"
}

@article{Wang:2025zuo,
    author = "Wang, Deng",
    title = "{Evidence for Cosmological Massive Neutrinos}",
    eprint = "2503.21026",
    archivePrefix = "arXiv",
    primaryClass = "astro-ph.CO",
    month = "3",
    year = "2025"
}

@article{RoyChoudhury:2025dhe,
    author = "Roy Choudhury, Shouvik",
    title = "{Cosmology in Extended Parameter Space with DESI Data Release 2 Baryon Acoustic Oscillations: A 2{\ensuremath{\sigma}}+ Detection of Nonzero Neutrino Masses with an Update on Dynamical Dark Energy and Lensing Anomaly}",
    eprint = "2504.15340",
    archivePrefix = "arXiv",
    primaryClass = "astro-ph.CO",
    doi = "10.3847/2041-8213/ade1cc",
    journal = "Astrophys. J. Lett.",
    volume = "986",
    number = "2",
    pages = "L31",
    year = "2025"
}

@article{Lesgourgues:2012uu,
    author = "Lesgourgues, Julien and Pastor, Sergio",
    title = "{Neutrino mass from Cosmology}",
    eprint = "1212.6154",
    archivePrefix = "arXiv",
    primaryClass = "hep-ph",
    doi = "10.1155/2012/608515",
    journal = "Adv. High Energy Phys.",
    volume = "2012",
    pages = "608515",
    year = "2012"
}

@article{Wong:2011ip,
    author = "Wong, Yvonne Y. Y.",
    title = "{Neutrino mass in cosmology: status and prospects}",
    eprint = "1111.1436",
    archivePrefix = "arXiv",
    primaryClass = "astro-ph.CO",
    reportNumber = "TTK-11-56",
    doi = "10.1146/annurev-nucl-102010-130252",
    journal = "Ann. Rev. Nucl. Part. Sci.",
    volume = "61",
    pages = "69--98",
    year = "2011"
}

@article{TopicalConvenersKNAbazajianJECarlstromATLee:2013bxd,
    author = "Abazajian, K. N. and others",
    collaboration = "Topical Conveners: K.N. Abazajian, J.E. Carlstrom, A.T. Lee",
    title = "{Neutrino Physics from the Cosmic Microwave Background and Large Scale Structure}",
    eprint = "1309.5383",
    archivePrefix = "arXiv",
    primaryClass = "astro-ph.CO",
    reportNumber = "FERMILAB-PUB-13-438-A",
    doi = "10.1016/j.astropartphys.2014.05.014",
    journal = "Astropart. Phys.",
    volume = "63",
    pages = "66--80",
    year = "2015"
}

@article{Lesgourgues:2014zoa,
    author = "Lesgourgues, Julien and Pastor, Sergio",
    title = "{Neutrino cosmology and Planck}",
    eprint = "1404.1740",
    archivePrefix = "arXiv",
    primaryClass = "hep-ph",
    reportNumber = "MITP-14-015",
    doi = "10.1088/1367-2630/16/6/065002",
    journal = "New J. Phys.",
    volume = "16",
    pages = "065002",
    year = "2014"
}

@article{Esteban:2024eli,
    author = "Esteban, Ivan and Gonzalez-Garcia, M. C. and Maltoni, Michele and Martinez-Soler, Ivan and Pinheiro, Jo{\~a}o Paulo and Schwetz, Thomas",
    title = "{NuFit-6.0: updated global analysis of three-flavor neutrino oscillations}",
    eprint = "2410.05380",
    archivePrefix = "arXiv",
    primaryClass = "hep-ph",
    reportNumber = "IFT-UAM/CSIC-24-140, YITP-SB-2024-24, IPPP/24/64, IPPP/24/64, IFT-UAM/CSIC-24-140, YITP-SB-2024-24",
    doi = "10.1007/JHEP12(2024)216",
    journal = "JHEP",
    volume = "12",
    pages = "216",
    year = "2024"
}

@article{Torrado:2020dgo,
    author = "Torrado, Jesus and Lewis, Antony",
    title = "{Cobaya: Code for Bayesian Analysis of hierarchical physical models}",
    eprint = "2005.05290",
    archivePrefix = "arXiv",
    primaryClass = "astro-ph.IM",
    reportNumber = "TTK-20-15",
    doi = "10.1088/1475-7516/2021/05/057",
    journal = "JCAP",
    volume = "05",
    pages = "057",
    year = "2021"
}

@article{Lewis:1999bs,
    author = "Lewis, Antony and Challinor, Anthony and Lasenby, Anthony",
    title = "{Efficient computation of CMB anisotropies in closed FRW models}",
    eprint = "astro-ph/9911177",
    archivePrefix = "arXiv",
    doi = "10.1086/309179",
    journal = "Astrophys. J.",
    volume = "538",
    pages = "473--476",
    year = "2000"
}

@article{Gelman:1992zz,
    author = "Gelman, Andrew and Rubin, Donald B.",
    title = "{Inference from Iterative Simulation Using Multiple Sequences}",
    doi = "10.1214/ss/1177011136",
    journal = "Statist. Sci.",
    volume = "7",
    pages = "457--472",
    year = "1992"
}

@article{Poulin:2018cxd,
    author = "Poulin, Vivian and Smith, Tristan L. and Karwal, Tanvi and Kamionkowski, Marc",
    title = "{Early Dark Energy Can Resolve The Hubble Tension}",
    eprint = "1811.04083",
    archivePrefix = "arXiv",
    primaryClass = "astro-ph.CO",
    doi = "10.1103/PhysRevLett.122.221301",
    journal = "Phys. Rev. Lett.",
    volume = "122",
    number = "22",
    pages = "221301",
    year = "2019"
}

@article{Poulin:2018dzj,
    author = "Poulin, Vivian and Smith, Tristan L. and Grin, Daniel and Karwal, Tanvi and Kamionkowski, Marc",
    title = "{Cosmological implications of ultralight axionlike fields}",
    eprint = "1806.10608",
    archivePrefix = "arXiv",
    primaryClass = "astro-ph.CO",
    doi = "10.1103/PhysRevD.98.083525",
    journal = "Phys. Rev. D",
    volume = "98",
    number = "8",
    pages = "083525",
    year = "2018"
}

@article{Poulin:2023lkg,
    author = "Poulin, Vivian and Smith, Tristan L. and Karwal, Tanvi",
    title = "{The Ups and Downs of Early Dark Energy solutions to the Hubble tension: a review of models, hints and constraints circa 2023}",
    eprint = "2302.09032",
    archivePrefix = "arXiv",
    primaryClass = "astro-ph.CO",
    month = "2",
    year = "2023"
}

@article{Lin:2019qug,
    author = "Lin, Meng-Xiang and Benevento, Giampaolo and Hu, Wayne and Raveri, Marco",
    title = "{Acoustic Dark Energy: Potential Conversion of the Hubble Tension}",
    eprint = "1905.12618",
    archivePrefix = "arXiv",
    primaryClass = "astro-ph.CO",
    doi = "10.1103/PhysRevD.100.063542",
    journal = "Phys. Rev. D",
    volume = "100",
    number = "6",
    pages = "063542",
    year = "2019"
}

@article{Niedermann:2019olb,
    author = "Niedermann, Florian and Sloth, Martin S.",
    title = "{New early dark energy}",
    eprint = "1910.10739",
    archivePrefix = "arXiv",
    primaryClass = "astro-ph.CO",
    doi = "10.1103/PhysRevD.103.L041303",
    journal = "Phys. Rev. D",
    volume = "103",
    number = "4",
    pages = "L041303",
    year = "2021"
}

@article{Karwal:2021vpk,
    author = "Karwal, Tanvi and Raveri, Marco and Jain, Bhuvnesh and Khoury, Justin and Trodden, Mark",
    title = "{Chameleon early dark energy and the Hubble tension}",
    eprint = "2106.13290",
    archivePrefix = "arXiv",
    primaryClass = "astro-ph.CO",
    doi = "10.1103/PhysRevD.105.063535",
    journal = "Phys. Rev. D",
    volume = "105",
    number = "6",
    pages = "063535",
    year = "2022"
}

@article{Ye:2020btb,
    author = "Ye, Gen and Piao, Yun-Song",
    title = "{Is the Hubble tension a hint of AdS phase around recombination?}",
    eprint = "2001.02451",
    archivePrefix = "arXiv",
    primaryClass = "astro-ph.CO",
    doi = "10.1103/PhysRevD.101.083507",
    journal = "Phys. Rev. D",
    volume = "101",
    number = "8",
    pages = "083507",
    year = "2020"
}

@inproceedings{Maki:1962lba,
    author = "Maki, Z. and Nakagawa, M. and Sakata, S.",
    title = "{Remarks on the unified model of elementary particles}",
    booktitle = "{11th International Conference on High-energy Physics}",
    pages = "663--666",
    year = "1962"
}

@article{Pontecorvo:1957qd,
    author = "Pontecorvo, B.",
    title = "{Inverse Beta Processes and Nonconservation of Lepton Charge}",
    journal = "Sov. Phys. JETP",
    volume = "7",
    pages = "172--173",
    year = "1958"
}

@article{ParticleDataGroup:2024cfk,
    author = "Navas, S. and others",
    collaboration = "Particle Data Group",
    title = "{Review of particle physics}",
    doi = "10.1103/PhysRevD.110.030001",
    journal = "Phys. Rev. D",
    volume = "110",
    number = "3",
    pages = "030001",
    year = "2024"
}

@misc{nu-fit2024,
    author        = {\textit{NuFIT 6.0}},
    year         = {2024},
    howpublished = {\url{www.nu-fit.org}},
    url          = {www.nu-fit.org}
}

@article{Davis:1968cp,
    author = "Davis, Jr., Raymond and Harmer, Don S. and Hoffman, Kenneth C.",
    title = "{Search for neutrinos from the sun}",
    doi = "10.1103/PhysRevLett.20.1205",
    journal = "Phys. Rev. Lett.",
    volume = "20",
    pages = "1205--1209",
    year = "1968"
}

@article{Bahcall:1976zz,
    author = "Bahcall, John N. and Davis, R.",
    title = "{Solar Neutrinos - a Scientific Puzzle}",
    doi = "10.1126/science.191.4224.264",
    journal = "Science",
    volume = "191",
    pages = "264--267",
    year = "1976"
}

@article{GALLEX:1994rym,
    author = "Anselmann, P. and others",
    collaboration = "GALLEX",
    title = "{First results from the Cr-51 neutrino source experiment with the GALLEX detector}",
    reportNumber = "DAPNIA-SPP-94-40, GX-65-1994, LNGS-94-111, MPI-H-V30-1994, ROM2F-94-47",
    doi = "10.1016/0370-2693(94)01586-2",
    journal = "Phys. Lett. B",
    volume = "342",
    pages = "440--450",
    year = "1995"
}

@article{SAGE:1994ctc,
    author = "Abdurashitov, J. N. and others",
    collaboration = "SAGE",
    title = "{Results from SAGE}",
    doi = "10.1016/0370-2693(94)90454-5",
    journal = "Phys. Lett. B",
    volume = "328",
    pages = "234--248",
    year = "1994"
}

@article{Super-Kamiokande:1998qwk,
    author = "Fukuda, Y. and others",
    collaboration = "Super-Kamiokande",
    title = "{Measurements of the solar neutrino flux from Super-Kamiokande's first 300 days}",
    eprint = "hep-ex/9805021",
    archivePrefix = "arXiv",
    reportNumber = "ICRR-417-98-13, ICRR-REPORT-417-98-13, UCI-98-4, CSUDH-HEP-98-02, KEK-PREPRINT-98-40, UMD-98-116, SBHEP-98-2, NGTHEP-98-02, OULNS-98-01, TKU-PAP-98-02, UWSEA-PUB-98-02, LSU-HEPA-2-98, SBHEP98-2, NGTHEP.98-02, TIT-HPE-98-05",
    doi = "10.1103/PhysRevLett.81.1158",
    journal = "Phys. Rev. Lett.",
    volume = "81",
    pages = "1158--1162",
    year = "1998",
    note = "[Erratum: Phys.Rev.Lett. 81, 4279 (1998)]"
}

@article{SNO:2001kpb,
    author = "Ahmad, Q. R. and others",
    collaboration = "SNO",
    title = "{Measurement of the rate of $\nu_e+d \to p+p+e^-$ interactions produced by $^8$B solar neutrinos at the Sudbury Neutrino Observatory}",
    eprint = "nucl-ex/0106015",
    archivePrefix = "arXiv",
    reportNumber = "UPR-0240E",
    doi = "10.1103/PhysRevLett.87.071301",
    journal = "Phys. Rev. Lett.",
    volume = "87",
    pages = "071301",
    year = "2001"
}

@article{Borexino:2008dzn,
    author = "Arpesella, C. and others",
    collaboration = "Borexino",
    title = "{Direct Measurement of the Be-7 Solar Neutrino Flux with 192 Days of Borexino Data}",
    eprint = "0805.3843",
    archivePrefix = "arXiv",
    primaryClass = "astro-ph",
    doi = "10.1103/PhysRevLett.101.091302",
    journal = "Phys. Rev. Lett.",
    volume = "101",
    pages = "091302",
    year = "2008"
}

@article{Super-Kamiokande:1998kpq,
    author = "Fukuda, Y. and others",
    collaboration = "Super-Kamiokande",
    title = "{Evidence for oscillation of atmospheric neutrinos}",
    eprint = "hep-ex/9807003",
    archivePrefix = "arXiv",
    reportNumber = "BU-98-17, ICRR-REPORT-422-98-18, UCI-98-8, KEK-PREPRINT-98-95, LSU-HEPA-5-98, UMD-98-003, SBHEP-98-5, TKU-PAP-98-06, TIT-HPE-98-09",
    doi = "10.1103/PhysRevLett.81.1562",
    journal = "Phys. Rev. Lett.",
    volume = "81",
    pages = "1562--1567",
    year = "1998"
}

@article{MACRO:2001fie,
    author = "Ambrosio, M. and others",
    collaboration = "MACRO",
    title = "{Matter effects in upward going muons and sterile neutrino oscillations}",
    eprint = "hep-ex/0106049",
    archivePrefix = "arXiv",
    doi = "10.1016/S0370-2693(01)00992-3",
    journal = "Phys. Lett. B",
    volume = "517",
    pages = "59--66",
    year = "2001"
}

@article{Soudan2:2003qqa,
    author = "Allison, W. W. M. and others",
    collaboration = "Soudan 2",
    title = "{Measurement of the L/E distributions of atmospheric neutrinos in Soudan 2 and their interpretation as neutrino oscillations}",
    eprint = "hep-ex/0307069",
    archivePrefix = "arXiv",
    doi = "10.1103/PhysRevD.68.113004",
    journal = "Phys. Rev. D",
    volume = "68",
    pages = "113004",
    year = "2003"
}

@article{IceCube:2019dqi,
    author = "Aartsen, M. G. and others",
    collaboration = "IceCube",
    title = "{Measurement of Atmospheric Tau Neutrino Appearance with IceCube DeepCore}",
    eprint = "1901.05366",
    archivePrefix = "arXiv",
    primaryClass = "hep-ex",
    doi = "10.1103/PhysRevD.99.032007",
    journal = "Phys. Rev. D",
    volume = "99",
    number = "3",
    pages = "032007",
    year = "2019"
}

@article{ANTARES:2018rtf,
    author = "Albert, A. and others",
    collaboration = "ANTARES",
    title = "{Measuring the atmospheric neutrino oscillation parameters and constraining the 3+1 neutrino model with ten years of ANTARES data}",
    eprint = "1812.08650",
    archivePrefix = "arXiv",
    primaryClass = "hep-ex",
    doi = "10.1007/JHEP06(2019)113",
    journal = "JHEP",
    volume = "06",
    pages = "113",
    year = "2019"
}

@article{K2K:2006yov,
    author = "Ahn, M. H. and others",
    collaboration = "K2K",
    title = "{Measurement of Neutrino Oscillation by the K2K Experiment}",
    eprint = "hep-ex/0606032",
    archivePrefix = "arXiv",
    doi = "10.1103/PhysRevD.74.072003",
    journal = "Phys. Rev. D",
    volume = "74",
    pages = "072003",
    year = "2006"
}

@article{MINOS:2014rjg,
    author = "Adamson, P. and others",
    collaboration = "MINOS",
    title = "{Combined Analysis of $\nu_{\mu}$ Disappearance and $\nu_{\mu} \rightarrow \nu_{e}$ Appearance in MINOS Using Accelerator and Atmospheric Neutrinos}",
    eprint = "1403.0867",
    archivePrefix = "arXiv",
    primaryClass = "hep-ex",
    reportNumber = "FERMILAB-PUB-14-028-E-PPD",
    doi = "10.1103/PhysRevLett.112.191801",
    journal = "Phys. Rev. Lett.",
    volume = "112",
    pages = "191801",
    year = "2014"
}

@article{MINOS:2020llm,
    author = "Adamson, P. and others",
    collaboration = "MINOS+",
    title = "{Precision Constraints for Three-Flavor Neutrino Oscillations from the Full MINOS+ and MINOS Dataset}",
    eprint = "2006.15208",
    archivePrefix = "arXiv",
    primaryClass = "hep-ex",
    reportNumber = "FERMILAB-PUB-20-253-ND",
    doi = "10.1103/PhysRevLett.125.131802",
    journal = "Phys. Rev. Lett.",
    volume = "125",
    number = "13",
    pages = "131802",
    year = "2020"
}

@article{OPERA:2018nar,
    author = "Agafonova, N. and others",
    collaboration = "OPERA",
    title = "{Final Results of the OPERA Experiment on $\nu_\tau$ Appearance in the CNGS Neutrino Beam}",
    eprint = "1804.04912",
    archivePrefix = "arXiv",
    primaryClass = "hep-ex",
    doi = "10.1103/PhysRevLett.120.211801",
    journal = "Phys. Rev. Lett.",
    volume = "120",
    number = "21",
    pages = "211801",
    year = "2018",
    note = "[Erratum: Phys.Rev.Lett. 121, 139901 (2018)]"
}

@article{Rubbia:2011ft,
    author = "Rubbia, C. and others",
    title = "{Underground operation of the ICARUS T600 LAr-TPC: first results}",
    eprint = "1106.0975",
    archivePrefix = "arXiv",
    primaryClass = "hep-ex",
    doi = "10.1088/1748-0221/6/07/P07011",
    journal = "JINST",
    volume = "6",
    pages = "P07011",
    year = "2011"
}

@article{T2K:2011ypd,
    author = "Abe, K. and others",
    collaboration = "T2K",
    title = "{Indication of Electron Neutrino Appearance from an Accelerator-produced Off-axis Muon Neutrino Beam}",
    eprint = "1106.2822",
    archivePrefix = "arXiv",
    primaryClass = "hep-ex",
    doi = "10.1103/PhysRevLett.107.041801",
    journal = "Phys. Rev. Lett.",
    volume = "107",
    pages = "041801",
    year = "2011"
}

@article{NOvA:2017abs,
    author = "Adamson, P. and others",
    collaboration = "NOvA",
    title = "{Constraints on Oscillation Parameters from $\nu_e$ Appearance and $\nu_\mu$ Disappearance in NOvA}",
    eprint = "1703.03328",
    archivePrefix = "arXiv",
    primaryClass = "hep-ex",
    reportNumber = "FERMILAB-PUB-17-065-ND",
    doi = "10.1103/PhysRevLett.118.231801",
    journal = "Phys. Rev. Lett.",
    volume = "118",
    number = "23",
    pages = "231801",
    year = "2017"
}

@article{KamLAND:2002uet,
    author = "Eguchi, K. and others",
    collaboration = "KamLAND",
    title = "{First results from KamLAND: Evidence for reactor anti-neutrino disappearance}",
    eprint = "hep-ex/0212021",
    archivePrefix = "arXiv",
    doi = "10.1103/PhysRevLett.90.021802",
    journal = "Phys. Rev. Lett.",
    volume = "90",
    pages = "021802",
    year = "2003"
}

@article{DoubleChooz:2011ymz,
    author = "Abe, Y. and others",
    collaboration = "Double Chooz",
    title = "{Indication of Reactor $\bar{\nu}_e$ Disappearance in the Double Chooz Experiment}",
    eprint = "1112.6353",
    archivePrefix = "arXiv",
    primaryClass = "hep-ex",
    doi = "10.1103/PhysRevLett.108.131801",
    journal = "Phys. Rev. Lett.",
    volume = "108",
    pages = "131801",
    year = "2012"
}

@article{DayaBay:2012fng,
    author = "An, F. P. and others",
    collaboration = "Daya Bay",
    title = "{Observation of electron-antineutrino disappearance at Daya Bay}",
    eprint = "1203.1669",
    archivePrefix = "arXiv",
    primaryClass = "hep-ex",
    doi = "10.1103/PhysRevLett.108.171803",
    journal = "Phys. Rev. Lett.",
    volume = "108",
    pages = "171803",
    year = "2012"
}

@article{RENO:2012mkc,
    author = "Ahn, J. K. and others",
    collaboration = "RENO",
    title = "{Observation of Reactor Electron Antineutrino Disappearance in the RENO Experiment}",
    eprint = "1204.0626",
    archivePrefix = "arXiv",
    primaryClass = "hep-ex",
    doi = "10.1103/PhysRevLett.108.191802",
    journal = "Phys. Rev. Lett.",
    volume = "108",
    pages = "191802",
    year = "2012"
}

@article{JUNO:2021vlw,
    author = "Abusleme, Angel and others",
    collaboration = "JUNO",
    title = "{JUNO physics and detector}",
    eprint = "2104.02565",
    archivePrefix = "arXiv",
    primaryClass = "hep-ex",
    doi = "10.1016/j.ppnp.2021.103927",
    journal = "Prog. Part. Nucl. Phys.",
    volume = "123",
    pages = "103927",
    year = "2022"
}

@article{Monreal:2009za,
    author = "Monreal, Benjamin and Formaggio, Joseph A.",
    title = "{Relativistic Cyclotron Radiation Detection of Tritium Decay Electrons as a New Technique for Measuring the Neutrino Mass}",
    eprint = "0904.2860",
    archivePrefix = "arXiv",
    primaryClass = "nucl-ex",
    doi = "10.1103/PhysRevD.80.051301",
    journal = "Phys. Rev. D",
    volume = "80",
    pages = "051301",
    year = "2009"
}

@article{nEXO:2021ujk,
    author = "Adhikari, G. and others",
    collaboration = "nEXO",
    title = "{nEXO: neutrinoless double beta decay search beyond 10$^{28}$ year half-life sensitivity}",
    eprint = "2106.16243",
    archivePrefix = "arXiv",
    primaryClass = "nucl-ex",
    doi = "10.1088/1361-6471/ac3631",
    journal = "J. Phys. G",
    volume = "49",
    number = "1",
    pages = "015104",
    year = "2022"
}

@article{LEGEND:2021bnm,
    author = "Abgrall, N. and others",
    collaboration = "LEGEND",
    title = "{The Large Enriched Germanium Experiment for Neutrinoless $\beta\beta$ Decay}: {LEGEND-1000 Preconceptual Design Report}",
    eprint = "2107.11462",
    archivePrefix = "arXiv",
    primaryClass = "physics.ins-det",
    month = "7",
    year = "2021"
}

@article{CUPID:2022puj,
    author = "Azzolini, O. and others",
    collaboration = "CUPID",
    title = "{Final Result on the Neutrinoless Double Beta Decay of $^{82}$Se with CUPID-0}",
    eprint = "2206.05130",
    archivePrefix = "arXiv",
    primaryClass = "hep-ex",
    doi = "10.1103/PhysRevLett.129.111801",
    journal = "Phys. Rev. Lett.",
    volume = "129",
    number = "11",
    pages = "111801",
    year = "2022"
}

@article{Breuval:2024lsv,
    author = "Breuval, Louise and Riess, Adam G. and Casertano, Stefano and Yuan, Wenlong and Macri, Lucas M. and Romaniello, Martino and Murakami, Yukei S. and Scolnic, Daniel and Anand, Gagandeep S. and Soszy{\'n}ski, Igor",
    title = "{Small Magellanic Cloud Cepheids Observed with the Hubble Space Telescope Provide a New Anchor for the SH0ES Distance Ladder}",
    eprint = "2404.08038",
    archivePrefix = "arXiv",
    primaryClass = "astro-ph.CO",
    doi = "10.3847/1538-4357/ad630e",
    journal = "Astrophys. J.",
    volume = "973",
    number = "1",
    pages = "30",
    year = "2024"
}

@article{Archidiacono:2020dvx,
    author = "Archidiacono, Maria and Hannestad, Steen and Lesgourgues, Julien",
    title = "{What will it take to measure individual neutrino mass states using cosmology?}",
    eprint = "2003.03354",
    archivePrefix = "arXiv",
    primaryClass = "astro-ph.CO",
    reportNumber = "TTK-20-05",
    doi = "10.1088/1475-7516/2020/09/021",
    journal = "JCAP",
    volume = "09",
    pages = "021",
    year = "2020"
}

@article{Pang:2025lvh,
    author = "Pang, Ye-Huang and Zhang, Xue and Huang, Qing-Guo",
    title = "{The impact of the Hubble tension on the evidence for dynamical dark energy}",
    eprint = "2503.21600",
    archivePrefix = "arXiv",
    primaryClass = "astro-ph.CO",
    doi = "10.1007/s11433-025-2713-8",
    journal = "Sci. China Phys. Mech. Astron.",
    volume = "68",
    number = "8",
    pages = "280410",
    year = "2025"
}

@article{Barua:2025adv,
    author = "Barua, Shubham and Desai, Shantanu",
    title = "{Cosmological constraints on neutrino masses in a second-order CPL dark energy model}",
    eprint = "2508.16238",
    archivePrefix = "arXiv",
    primaryClass = "astro-ph.CO",
    doi = "10.1016/j.dark.2026.102229",
    journal = "Phys. Dark Univ.",
    volume = "51",
    pages = "102229",
    year = "2026"
}

@article{Nair:2025uyn,
    author = "Nair, Gowri S. and Chakraborty, Amlan and Amendola, Luca and Das, Subinoy",
    title = "{Neutrino mass constraints in the context of 4-parameter dark energy equation of state and DESI DR2 observations}",
    eprint = "2512.08752",
    archivePrefix = "arXiv",
    primaryClass = "astro-ph.CO",
    month = "12",
    year = "2025"
}

@article{Raveri:2018wln,
    author = "Raveri, Marco and Hu, Wayne",
    title = "{Concordance and Discordance in Cosmology}",
    eprint = "1806.04649",
    archivePrefix = "arXiv",
    primaryClass = "astro-ph.CO",
    doi = "10.1103/PhysRevD.99.043506",
    journal = "Phys. Rev. D",
    volume = "99",
    number = "4",
    pages = "043506",
    year = "2019"
}

@article{Cartis:2018xum,
    author = "Cartis, Coralia and Fiala, Jan and Marteau, Benjamin and Roberts, Lindon",
    title = "{Improving the Flexibility and Robustness of Model-Based Derivative-Free Optimization Solvers}",
    eprint = "1804.00154",
    archivePrefix = "arXiv",
    primaryClass = "math.OC",
    month = "3",
    year = "2018"
}
\end{document}